\documentclass[%
 reprint,
superscriptaddress,
 amsmath,amssymb,
 aps,
]{revtex4-2}

\usepackage{hyperref}
\usepackage{graphicx}
\usepackage{dcolumn}
\usepackage{bm}
\usepackage{verbatim}
\usepackage{mathtools}
\usepackage{amsmath}
\usepackage{amsthm}
\usepackage{amssymb}
\newcommand{\mc}{\mathcal}
\newcommand{\mf}{\mathfrak}
\newcommand{\msf}{\mathsf}
\renewcommand{\d}{\mathrm{d}}
\newcommand{\id}{\text{id}}
\newcommand{\ket}[1]{|#1\rangle}
\newcommand{\bra}[1]{\langle #1|}
\newcommand{\op}[2]{|#1\rangle\langle #2|}

\newcommand{\tr}{\mathrm{Tr}}
\newcommand{\A}{\mathsf{A}}
\newcommand{\B}{\mathsf{B}}
\newcommand{\C}{\mathsf{C}}
\usepackage{color}
\definecolor{cool_green}{rgb}{0.0, 0.5, 0.0}
\definecolor{orange}{rgb}{1, .5, 0.0}

\newcommand{\he}[1]{{\color{orange} #1}}

\newtheorem{proposition}{Proposition}

\begin{document}

\preprint{APS/123-QED}

\title{Activation of Network Steering for Two Qubits}
\thanks{A footnote to the article title}%

\author{Samihr Hermes}
\email{shermes2@illinois.edu}
\affiliation{Department of Physics, University of Illinois Urbana-Champaign, Urbana, IL, USA}
\author{Ha Eum Kim}%
\email{haeumkim@illinois.edu}
\affiliation{Department of Electrical and Computer Engineering, Coordinated Science Laboratory,
University of Illinois Urbana-Champaign, Urbana, IL, USA}
\author{Eric Chitambar}%
 \email{echitamb@illinois.edu}
\affiliation{Department of Electrical and Computer Engineering, Coordinated Science Laboratory,
University of Illinois Urbana-Champaign, Urbana, IL, USA}%

\date{\today}

\begin{abstract}
Quantum steering is a nonlocal effect that has recently been studied in networks with multiple entanglement sources.
Interestingly, it is possible for the joint network state to be steered using source states that are unsteerable themselves, an effect known as activation of network steering.
In this work, we show that network steering activation is possible even for the simplest case of two-qubit states. 
The canonical example is the isotropic state $w(v)$ which is unsteerable for visibility $v\leq 1/2$, and yet we find that $w(v_1)\otimes w(v_2)$ is network steerable whenever $v_{1}v_{2}\leq (0.477)^2$.
Our method involves constructing network steering witnesses that are strictly weaker than standard entanglement witnesses.
This provides the first robust example of network steering activation without entanglement swapping, demonstrating that the two are qualitatively distinct quantum phenomena.

\end{abstract}

\maketitle




Entanglement detection is a central task in quantum information science.
The standard approach to entanglement detection involves the use of entanglement witnesses, which are special observables whose expected value on a given state can certify its entanglement \cite{Horodecki1996,Terhal2000}.
However, the use of entanglement witnesses requires a relatively high degree of confidence in the measurement apparatus and its stability over a number of uses.
Relaxing these requirements leads to the problem of device independent entanglement detection \cite{Brunner2014}.  
In the one-sided device-independent setting, the measurement devices of some parties are untrusted or uncharacterized, while those of the remaining parties are trusted.
This scenario arises in a variety of applications, such as quantum communication over a network with a combination of trusted and untrusted nodes \cite{Cavalcanti2016, Jones2021}.
Here, one is able to certify the entanglement in some state by showing that it demonstrates the nonlocal effect of Einstein-Podolsky-Rosen (EPR) steering \cite{Wiseman2007, JWD2007}, an embodiment of Einstein's spooky action at a distance.

Remarkably, there exists entangled states that cannot exhibit EPR steering \cite{Werner1989, Wiseman2007, Quintino2015}, a phenomenon most heavily studied in bipartite states $\rho^{\A\B}$ shared between Alice ($\A$) and Bob ($\B$).
This suggests that EPR steerability and entanglement are different quantum resources.
However, such an interpretation only holds when having access to a single copy of the state.
Examples are known in which multiple copies of the same unsteerable state can be jointly steered \cite{Quintino2016, Hsieh2016, Uola2020}.
More generally, it is possible that the joint state $\rho_1^{\A_1\B_1}\otimes \rho_2^{\A_2\B_2}$ is $\B_1\B_2\to\A_1\A_2$ steerable even though the individual states $\rho_1^{\A_1\B_1}$ and $\rho_2^{\A_2\B_2}$ are $\B_i\to\A_i$ unsteerable, an effect known as bipartite steering activation.
This phenomenon leaves open the intriguing possibility that all entangled states have some intrinsic form of steerability, a resource that can be activated when combined with other states in the right way.

\begin{figure}[t]
\includegraphics[width=0.45\textwidth]{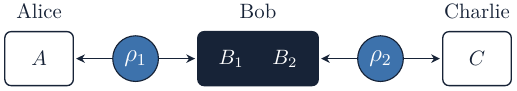}
\caption{The bilocal quantum network. Two independent sources, indicated by the blue circles, distribute bipartite states $\rho_1^{\A\B_1}$ and $\rho_2^{\B_2\C}$ to Alice and Bob,
    and to Bob and Charlie, respectively. Bob's central station receives two systems $\B_1\B_2$. The dark blue box represents Bob's untrusted measurement apparatus, also referred to as a black box device. White boxes represent Alice's and Charlie's trusted devices.}
\label{fig:bilocal-network}
\end{figure}

One route for exploring this idea is to go beyond standard bipartite steering and adopt a broader concept of steerability within quantum networks \cite{Jones2021,Yang2023,Chen2024,Jiang2024,Sarkar2024}.
The basic idea is to separate Alice's subsystems $\A_1\A_2$ into different laboratories, a constraint most naturally accomplished by introducing a third party Charlie ($\C$).
This simple scenario is referred to as the bilocal network \cite{Branciard2010,Branciard2012,Fritz2012,Tavakoli2014,Tavakoli2022, Li2025,Li2025ANN}, and it has two independent quantum sources distributing the joint state $\rho^{\A\B_1}_1\otimes\rho_2^{\B_2\C}$ with Bob receiving systems $\B\equiv\B_1\B_2$ at his central station (see Fig. \ref{fig:bilocal-network}).
As originally proposed in Ref. \cite{Jones2021}, his joint measurement on system $\B$ is said to demonstrate $\B\to \A\!:\!\C$ network steering if it generates a post-measurement assemblage $\{\tau^{\A\C}_{b|y}\}$ for Alice and Charlie that fails to satisfy a network local hidden (NLHS) model.
Each $\tau^{\A\C}_{b|y}$ in the assemblage is a subnormalized density matrix representing the joint state obtained when Bob receives measurement outcome $b$ given his choice of measurement setting $y$.
To satisfy an NLHS model means that there exists local ``hidden'' states $\{\alpha_r^\A\}_{r\in\mc{R}}$ and $\{\gamma_s^\C\}_{s\in\mc{S}}$ such that
\begin{equation}
\label{eq:intro_nlhs}
\tau_{b|y}^{\mathrm{AC}}
=
\int \mathrm{d}\mu(r)\mathrm{d}\nu(s)
p(b|y,r,s)\,
\alpha_{r}^{\mathrm{A}}\otimes \gamma_{s}^{\mathrm{C}},
\end{equation}
where $\mu$, $\nu$ are probability measures and $p(b|y,r,s)$ describes a stochastic map.
One can easily see that when both $\rho_1^{\A\B_1}$ and $\rho_2^{\B_2\C}$ are separable (i.e. unentangled), then the resulting assemblage $\{\tau_{b|y}^{\A\C}\}$ will always satisfy an NLHS model and hence not be network steerable.
Therefore, any demonstration of network steering certifies the entanglement in at least one of the source states, without needing to know anything more about Bob's measurement device besides the values of its classical input/output variables.

We say that unsteerable states $\rho^{\A\B_1}_1$ and $\rho_{2}^{\B_2\C}$ demonstrate network steering activation if $\rho^{\A\B_1}_1\otimes\rho_2^{\B_2\C}$ is $\B\to \A\!:\!\C$ network steerable.
Notice that network steering activation is a weaker effect than standard bipartite steering activation.
Indeed, if the state $\rho^{\A\B_1}_1\otimes\rho_2^{\B_2\C}$ is $\B\to \A\C$ steerable (where we view $\A\C$ in the same laboratory), then it is also $\B\to\A\!:\!\C$ network steerable.
This is because the post-measurement assemblage $\{\tau_{b|y}^{\A\C}\}$ in $\B\to \A\C$ steering must defy the most general local hidden state (LHS) model, which allows for entangled hidden states on system $\A\C$.
In contrast, for $\B\to\A\!:\!\C$ network steering, one only needs to consider hidden states that are prepared independently on $\A\!:\!\C$, as shown in Eq. \eqref{eq:intro_nlhs}. 
Consequently, in the multi-copy scenario, network steering may offer a more accessible route to one-sided device-independent entanglement certification than standard bipartite steering.

In this work, we show that such a realization indeed holds for a wide class of two-qubit mixed states.
Our main result shows that for any pair of two-qubit states, their joint state $\rho^{\A\B_1}_1\otimes\rho_2^{\B_2\C}$ is network steerable whenever
\begin{align}
    [4F_2^+(\rho^{\A\B_1})-1]\cdot  [4F_2^+(\rho^{\B_2\C})-1]> (1.433)^2,
\end{align}
where $F_d^+(\rho)=\max_{U}\bra{\Phi_d^+}(U\otimes \mathbb{I})\rho(U\otimes \mathbb{I})^\dagger\ket{\Phi_d^+}$ is the fully entangled fraction of $\rho$, with $\ket{\Phi^+_d}=\sqrt{1/d}\sum_{i=1}^d\ket{ii}$.
This result is particularly noteworthy when considering the isotropic state $w(v)=v\op{\Phi^+_2}{\Phi^+_2}+(1-v)\mathbb{I}\otimes\mathbb{I}/4$ whose entangled fraction is given by $F_2^+(w(v))=(1+3v)/4$.
It is known that $w(v)$ is separable iff $[4F^+_2(w(v))-1]>1$ and steerable iff $[4F^+_2(w(v))-1]>3/2$ \cite{ZhangChitambar2024, Renner2024}.
Our result therefore shows network steering activation of $w(v)^{\A\B_1}\otimes w(v)^{\B_2\C}$ in the region $[4F^+_2(w(v))-1]\in (1.433, 1.50]$, equivalently when $0.478<v\leq 1/2$.

Very recently, it was discovered that $w(1/3)^{\A\B_1}\otimes w(1/3)^{\B_2\C}$ is $\B\to\A\C$ bipartite steerable at the threshold value $F_2^+=5/8$ \cite{2610.06642}.
However, this result is not robust and fails to certify entanglement beyond the threshold value $v=1/3$.
By generalizing the problem to $\B\to\A\!:\!\C$ network steerability in this work, we are able to establish a more robust activation region.
Our approach involves analyzing the specific assemblage $\{\overline{\tau}^{\A\C}_{b|y}\}$ obtained when Bob performs a random rotated Bell state measurement (RBSM) across systems $\B_1\B_2$.
We show that this assemblage fails to admit NLHS model.
At the same time, we observe that, interestingly, $\{\overline{\tau}^{\A\C}_{b|y}\}$ does satisfy an LHS model.
Hence, our findings are able to establish the $\B\to \A\!:\!\C$ network steerability of $w(v_1)^{\A\B_1}\otimes w(v_2)^{\B_2\C}$ but \textit{not} its $\B\to \A\C$ bipartite steerability.

On a technical level, our activation result involves exploiting the separability of the local states in an NLHS model.
Consequently, any measurement by Bob that generates entanglement between Alice and Charlie constitutes an instance of network steering, and all previous examples of activation have exploited this fact \cite{Jones2021}.
However, the converse to this is not true: mere separability of the assemblage states $\tau_{b|y}^{\A\C}$ does not imply that they satisfy an NLHS model, and the examples in this work demonstrate this fact.
Specifically, the network steering witnesses we present below go inside the set of separable assemblages and distinguish the NLHS assemblages from the more general separable LHS assemblages that are generated by entangled hidden states.
We are therefore able to certify entanglement in the joint source $\rho^{\A\B_1}_1\otimes\rho_2^{\B_2\C}$ by measuring a witness on $\tau_{b|y}^{\A\C}$ that is strictly stronger than a standard entanglement witness, as it is even able to detect separable non-NLHS assemblages.

\medskip

\noindent\textit{Bilocal assemblage games --} We begin the presentation of our results by introducing a game-theoretic approach for witnessing network steering in the bilocal network \cite{Yin2015, Hsieh2016}.
Suppose that $\mc{Y}$ and $\mc{B}$ are fixed sets representing the measurement settings and outcomes for Bob, respectively.
We assume both are topological spaces equipped with $\sigma$-algebras.
A bilocal assemblage game $\mathfrak{G}(W_{b|y},\omega,\nu)$ is defined by a family of test observables $\{W_{b|y}\}_{b\in\mc{B},y\in\mc{Y}}$ along with probability measures $\omega$ and $\nu$ over $\mc{Y}$ and $\mc{B}$, respectively. 
Given an assemblage $\tau$, its average score in game $\mathfrak{G}(W_{b|y},\omega,\nu)$ is given by
\begin{align}\label{eq:linear-witness}
    \mc{S}(\tau;\mathfrak{G}) &\coloneqq \int \mathrm{d}\omega(y)\int d\nu(b)\mathrm{Tr}[W_{b|y}\tau_{b|y}],
    \end{align}
and we denote the supreme score among all NLHS assemblages as
\begin{align}
    \mathsf{NLHS}(\mf{G}) &\coloneqq \sup\{ \mc{S}(\tau;\mathfrak{G}):\ \tau\text{ admits an NLHS model}\}.\label{eq:upper-bound}\notag
\end{align}
Operationally, we can interpret Eq. \eqref{eq:linear-witness} as the averaged measured value when Alice and Bob are given $(b,y)$, and they measure observable $W_{b|y}$ on their shared ensemble state $\tau_{b|y}$.
A value $\mc{S}(\tau;\mathfrak{G})>\mathsf{NLHS}(\mf{G})$ therefore certifies the network steering of $\tau$, and we refer to the family of observables $\{W_{b|y}\}$ as a network steering witness.  

\medskip

\noindent\textit{The RBSM assemblage --}  We now introduce a two-qubit assemblage emerging in the bilocal network.
While this assemblage has an infinite number of measurement settings for Bob, we show later that assemblages with a finite number of settings can also be used to demonstrate similar types of network steering.
Let
\begin{align}
P_{\Phi^\pm}&=\op{\Phi^{\pm}}{\Phi^{\pm}} &P_{\Psi^\pm}&=\op{\Psi^{\pm}}{\Psi^{\pm}}
\end{align}
be projectors onto the four Bell states 
$\ket{\Phi^{\pm}}=\frac{1}{\sqrt{2}}(\ket{00}\pm\ket{11})$ and $\ket{\Psi^{\pm}}=\frac{1}{\sqrt{2}}(\ket{01}\pm\ket{10})$, and they constitute a complete set of effects for the so-called Bell state measurement (BSM). 
They expand in the Pauli basis as $P_{b}=\frac{1}{4}(\mathbb{I}\otimes\mathbb{I}+\sum_{k=1}^3(\Lambda_b)_{kk}\sigma_k\otimes\sigma_k)$ and have diagonal correlation matrices 
\begin{subequations}
  \begin{align}
    \Lambda_{\Phi^{+}}&=\mathrm{diag}(1,-1,1),\ \Lambda_{\Phi^{-}}=\mathrm{diag}(-1,1,1),\\
    \Lambda_{\Psi^{+}}&=\mathrm{diag}(1,1,-1),\ \Lambda_{\Psi^{-}}=\mathrm{diag}(-1,-1,-1).
\end{align}
\end{subequations}
The well-known isomorphsim $\mathrm{SU}(2)\setminus\mathbb{Z}_2\cong\mathrm{SO}(3)$ allows for any $R\in\mathrm{SO}(3)$ to be uniquely identified with a pair of unitaries $\pm U_R\in \mathrm{SU}(2)$ such that $U_R\sigma_k U_R^\dagger =\sum_{m=1}^3R_{mk}\sigma_m$.
Then for arbitrary $R,S\in \mathrm{SO}(3)$, a rotated BSM (RBSM) is defined by the projectors
\begin{align}
    P_{b|R,S}:&=(U_R\otimes V_S)P_b(U_R\otimes V_S)^\dagger\qquad b\in\{\Phi^{\pm},\Psi^{\pm}\}\notag\\
    &=\frac{1}{4}(\mathbb{I}\otimes\mathbb{I}+\sum_{i,j=1}^{3}(R\Lambda_{b}S^{\mathrm{T}})_{ij}\sigma_{i}\otimes\sigma_{j}).\label{Eq:rotated-projector}
\end{align}

We consider the two-qubit assemblage $\overline{\tau}^{\A\C}$ obtained by performing an RBSM on systems $\B=\B_1\B_2$ of $w^{\msf{A}\msf{B}_1}(v_1)\otimes w^{\msf{B}_2\msf{C}}(v_2)$.
Here, Bob is free to perform any RBSM, and we identify his measurement setting by a pair $R,S\in \mathrm{SO}(3)$.
To compute the post-measurement assemblage, it is convenient to note that $w(v)=(\mathcal{D}_{v}\otimes \mathrm{id})(P_{\Phi^{+}})$,
where $\mathcal{D}_{v}(X)=vX+(1-v)\mathrm{Tr}(X)\frac{\mathbb{I}}{2}$ is the qubit depolarizing map.
Then
\begin{align}
    \overline{\tau}_{b|R,S}(v_{1},v_{2}) &= \tr_{\mathsf{B}}[ P_{b|R,S}^{\msf{B}}(\mc{D}^{\mathsf{A}}_{v_1}\otimes\mc{D}^{\msf{C}}_{v_2}\otimes \id^{\msf{B}}(P_{\Phi^{+}}\!\otimes \!P_{\Phi^{+}}\!)] \notag\\
    &=\frac{1}{16}(\mathbb{I}\otimes \mathbb{I}+v_{1}v_{2}(4P_{b|R,S}-\mathbb{I}\otimes\mathbb{I})) \label{Eq:tau-RBSM} \\
    &= \frac{1}{16}(\mathbb{I}\otimes\mathbb{I}+v_{1}v_{2}\sum_{i,j=1}^{3}(R\Lambda_{b}S^{\mathrm{T}})_{ij} \sigma_{i}\otimes \sigma_{j}),\nonumber
\end{align}
where we use the facts that $\mathcal{D}_{v}(\mathbb{I})$ and $\mathcal{D}_{v}(\sigma_{k})=v\sigma_{k}$.

We now define a bilocal assemblage game that can be used to identify values $(v_1,v_2)$ for which $\overline{\tau}_{b|R,S}(v_1,v_2)$ fails to satisfy an NLHS model.
Based on the form of Eq. \eqref{Eq:tau-RBSM}, we are motivated to consider the witness given by observables
\begin{equation}
W_{b|R,S}\coloneqq\frac{4 P_{b|R,S}-\mathbb{I}\otimes\mathbb{I}}{3},\label{Eq:Witness-tau}
\end{equation}
which are traceless and satisfying $W_{b|R,S}\in[-\mathbb{I},\mathbb{I}]$.
The measurement settings are chosen from  $\mc{Y}=\mathrm{SO}(3)\times\mathrm{SO}(3)$ with $\hat{\omega}\times\hat{\omega}$ denoting the product Haar measure on $\mc{Y}$.
The outcome set is simply $\mc{B}=\{\Phi^{\pm},\Psi^{\pm}\}$ with a uniform pmf.
Denoting this game by $\mf{G}_H$, one can readily compute that
\begin{align}
\label{Eq:RBSM-score}
    \mc{S}(\overline{\tau}_{b|R,S},\mf{G}_H)=\frac{v_1v_2}{4}.
\end{align}
Indeed, combining Eqns. \eqref{Eq:tau-RBSM} and \eqref{Eq:Witness-tau} with the facts that $\mathrm{Tr}[4 P_{b|R,S}-\mathbb{I}\otimes\mathbb{I}]=0$ and $\mathrm{Tr}[(4 P_{b|R,S}-\mathbb{I}\otimes\mathbb{I})^{2}]=12$ yields $\mathrm{Tr}[W_{b|R,S}\tau_{b|R,S}]=\frac{v_{1}v_{2}}{4}$ for every $b,R,S$.

On the other hand, for an arbitrary NLHS assemblage with local states parametrized by their Bloch vectors $\alpha_{\vec{r}}=\frac{1}{2}(\mathbb{I}+\vec{r}\cdot\vec{\sigma})$ and $\gamma_{\vec{s}}=\frac{1}{2}(\mathbb{I}+\vec{s}\cdot\vec{\sigma})$ \footnote{An explanation for why such a parametrization of hidden states holds wlog is given in Appendix A of Ref. \cite{2610.06642}.}, 
we have
\begin{align}
    \tr[W_{b|R,S}(\alpha_{\vec{r}}\otimes\gamma_{\vec{s}})]=\frac{1}{3}\vec{r}^{\mathtt{T}}R\Lambda_{b}S^{\mathtt{T}}\vec{s}.
\end{align}
Then substituting in Eq. \eqref{eq:intro_nlhs} allows us to compute,
\begin{align}
     \mathsf{NLHS}(\mf{G}_H)&=\frac{1}{12}\sup_{\{\nu,\lambda,p\}}\int d\hat{\omega}(R)d\hat{\omega}(S)\int d\nu(\vec{r})d\lambda(\vec{s})\notag\\
     &\qquad\qquad\qquad\times\sum_bp(b|R,S,\vec{r},\vec{s})\vec{r}^{\mathtt{T}}R\Lambda_{b}S^{\mathtt{T}}\vec{s}\notag\\
     &=\frac{1}{12}\max_{|\hat{r}|,|\hat{s}|=1}\int\mathrm{d}\hat{\omega}(R)\mathrm{d}\hat{\omega}(S)\max_{b}\hat{r}^{\mathtt{T}}R\Lambda_{b}S^{\mathtt{T}}\hat{s}\notag\\
     &=\frac{1}{12}\!\int \mathrm{d}\hat{r}\mathrm{d}\hat{s}\;\max_{b}\hat{r}^{\mathrm{T}}\Lambda_{b}\hat{s}:=\frac{g}{12},\label{eq:deterministic-model}
\end{align}
where the second equality uses Fubini's theorem to switch the order of integration and the fact that $\max_b \vec{r}^{\mathtt{T}}R\Lambda_{b}S^{\mathtt{T}}\vec{s}\geq 0$ for any fixed $\vec{r},\vec{s},R,S$ since $\sum_b\Lambda_b=0$, and the third equality uses the fact that for each fixed $\hat{s}$, the vector $S^{\mathtt{T}}\hat{s}$ is distributed on the surface of the unit sphere with uniform measure $d\hat{s}:=\frac{d\Omega(\hat{s})}{4\pi}$ whenever $S$ is Haar uniform, and likewise for $\hat{r}^{\mathtt{T}} R$.
Combined with Eq. \eqref{Eq:RBSM-score}, we therefore conclude that $\overline{\tau}(v_1,v_2)$ fails to satisfy an NLHS model whenever
\begin{align}
    v_1v_2>\frac{g}{3}.
\end{align}
We shown in the Supplemental Material, the value of $g$ is given by
\begin{align}
    g&=\int\d\hat{r}\d\hat{s}\sum_{k}|r_ks_k|-\int\d\hat{r}\d\hat{s}\min_k|r_k s_k|\notag\\
    &=\frac{3}{4}-I_{\min}\approx 0.685,
\end{align}
where $I_{\min}=\int\d\hat{r}\d\hat{s}\min_k|r_k s_k|$.
This yields a threshold value of $g/3\approx 0.228$.

\medskip


\noindent\textit{An NLHS model for the RBSM assemblage --}
The Haar average over measurement settings in Eq.~\eqref{eq:deterministic-model} allows Bob to attain the NLHS bound $g/12$ with any pair of pure hidden states.
We exploit this freedom to construct a rotationally invariant ensemble of hidden states that reproduces the entire RBSM assemblage $\overline{\tau}$ at $v_1v_2=g/3$.

The two sources independently sample uniformly distributed Bloch vectors $\hat{r}$ and $\hat{s}$ and send them to Bob, while Alice and Charlie receive the corresponding pure states, respectively.
Given settings $R,S$, Bob announces the outcome $b$ maximizing $\hat{r}^{\mathtt{T}}R\Lambda_b S^{\mathtt{T}}\hat{s}$, breaking ties uniformly at random.

Conditioning on Bob's announcement correlates the two initially independent Bloch vectors.
Since simultaneously reversing both vectors leaves Bob's choice unchanged, each conditional state has maximally mixed marginals.
Furthermore, the symmetries of the Bell basis ensure that all four outcomes are equally likely and that their correlation matrices are proportional to $R\Lambda_b S^{\mathtt{T}}$ with a common proportionality factor (see Supplemental Material~\ref{sec:NLHS-for-RSBM}).
The resulting assemblage thus has precisely the form of Eq.~\eqref{Eq:tau-RBSM}, with only the visibility left to determine.
Since the model attains the optimal score $g/12$, Eq.~\eqref{Eq:RBSM-score} fixes the visibility at $v_1v_2=g/3$.

\begin{figure}[t]
\includegraphics[width=0.49\textwidth]{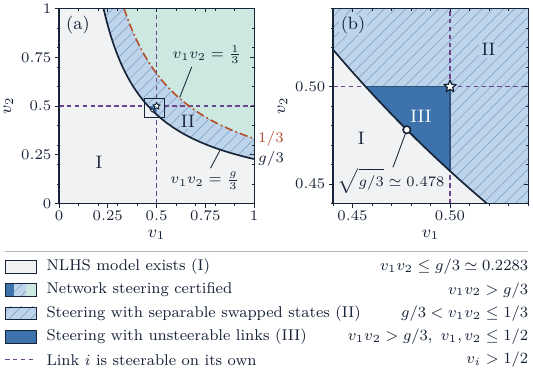}
\caption{(a) In the closed region bounded by the solid black hyperbola $v_{1}v_{2}=g/3$, an NLHS model exists (region I) and the witness $\{W_{b|R,S}\}$ certifies network quantum steering in the complementary regions. In the hatched region $g/3<v_{1}v_{2}\leq1/3$ (region II), every conditional state in the assemblage is separable, yet no NLHS model exists. Above the dashed red hyperbola, where $v_{1}v_{2}>1/3$, the swapped states are entangled. (b) In the dark blue region (region III), we observe activation of NQS. In this region, both links are individually unsteerable for all POVMs, yet NQS is certified. The white circle marks $v_{1}=v_{2}=\sqrt{g/3}$ and the star correspond to $v_{1}=v_{2}=1/2$.}
\label{fig:regions}
\end{figure}

The main results of the RBSM assemblage for visibilities $(v_1,v_2)$ are summarized in Fig. \ref{fig:regions}.
The assemblage admits an NLHS model iff $v_{1}v_{2}\leq g/3$.
For two copies of $w(v)$,  activation of network steering occurs when $0.478\approx\sqrt{g/3}<v\leq 1/2$.
In the region $g/3\leq v_1v_2\leq 1$, network steering is realized with the assemblage states $\overline{\tau}_{b|R,S}$ being separable.
This is the region for which the witnesses $\{W_{b|R,S}\}$ provide a fine-graining on the set of separable assemblages and distinguish separate NLHS assembles from non-separable ones.

A close examination of Eq. \eqref{eq:deterministic-model} shows that we never used the assumption of independent sources in our derivation of $\mathsf{NLHS}(\mathfrak{G}_{H})=g/12$.
The key restriction is that the hidden states are classically-correlated product states $\alpha_r^{\A}\otimes\gamma_s^{\C}$.
Hence, the optimal score of $g/3$ for the RBSM assemblage game will hold even if we consider models in which separable hidden states are shared between Alice and Charlie \cite{Sarkar2024}.
To go beyond the $g/3$ bound using a hidden state model, entangled hidden states are needed.
With shared entanglement, $\A\C$ are essentially treated as subsystems in the same laboratory, and the setting reduces to standard bipartite steering $\B\to \A\C$.
In this case, an LHS model for the RBSM assemblage can be constructed for larger visibilities.
Indeed, since
\begin{align}
    \mc{D}^{\B_1}_{v_1}\otimes \mc{D}_{v_2}^{\B_2}(P_{b|R,S})=\mc{D}^{\B_1\B_2}_{v_1v_2}(P_{b|R,S}),
\end{align}
where $\mc{D}^{\B_1\B_2}_{v_1v_2}$ is the two-qubit depolarizing map with visibility $v_1v_2$, the RBSM assemblage is equivalently obtained through measurements $P_{b|R,S}$ on the $4\otimes 4$ isotropic state.
However, the latter is known to be unsteerable under projective measurements iff $v_1v_2\le 13/36$~\cite{Wiseman2007, Hsieh2016}.
Thus, in the region $g/3<v_{1}v_{2}\leq 13/36$ we have witnessed $\B\to \A:\C$ network steering but not $\B\to \A\C$ bipartite steering.


\medskip

\noindent\textit{Activation with finite settings --} The bilocal assemblage game $\mathfrak{G}_H$ involves an infinite set of measurement settings, $\mc{Y}=\mathrm{SO}(3)\times\mathrm{SO}{(3)}$.
However, we can also realize network steering of the states $w(v_1)\otimes w(v_2)$ using finite measurement settings.
Notice that in computing NLHS threshold $\mathsf{NLHS}(\mf{G}_H)$, we only used the fact that $\mc{Y}=\mathrm{SO}(3)\times\mathrm{SO}(3)$ in the last line of Eq. \eqref{eq:deterministic-model}.
However, if we let $G\times G$ be any finite subgroup of $\mathrm{SO}(3)\times\mathrm{SO}(3)$ with elements $(R_i,S_j)$ chosen uniformly, then the corresponding bilocal assemblage game $\mathfrak{G}_{G}$ satisfies
\begin{align}\label{eq:finite-game-NLHS}
    \mathsf{NLHS}(\mf{G}_{G})&=\frac{1}{12|G|^2}\max_{\hat{r},\hat{s}}\!\sum_{i,j=1}^{|G|}\max_b\left[\hat{r}^{\mathtt{T}}R_i\Lambda_{b}S_j^{\mathtt{T}}\hat{s}\right].
\end{align}
In the Supplemental Material, we present a measurement for Bob consisting of $18$ measurement settings that demonstrates network steering whenever $v_1v_2>\sqrt{42}/27\approx (0.49)^2$.
The measurement is built using a representation of the tetrahedral group in $\mathbb{R}^3$.
Other finite subgroups can also be used to achieve activation.

\medskip

\noindent\textit{Activation and the fully entangled fraction --}  We close this letter by generalizing our results to more two-qubit states and observe a connection with the fully entangled fraction $F^+_2$.
Although our attention thus far has focused on the isotropic state $w(v)$, the steerability of these states implies steerability for a wider range of states.
Note that if $\rho^{\A\B_1}\mapsto \sigma^{\A\B_1}$ and $\rho^{\B_2\C}\mapsto \sigma^{\B_2\C}$ by two independent maps each implementable by local operations with shared randomness (LOSR), then the network steerability of $\sigma^{\A\B_1}\otimes\sigma^{\B_2\C}$ implies the network steerability of $\rho^{\A\B_1}\otimes \rho^{\B_2\C}$ \cite{Gallego2015}.
Since any two-qubit state $\rho$ can be converted to the isotropic state $w(v)$ by LOSR with $v=(4F^+_2(\rho)-1)/3$ \cite{Horodecki1999b}, our results imply that $\rho_1^{\A\B_1}\otimes\rho_{2}^{\B_2\C}$ is $\B\to\A:\C$ network steerable whenever 
\begin{align}
    [4F_2^+(\rho^{\A\B_1})-1][4F_2^+(\rho^{\B_2\C})-1]>3g\approx 2.052.
\end{align}
For the special case of identical states $\rho^{\A\B_1}=\rho^{\B_2\C}\equiv\rho$, this condition reduces to $F_2^+(\rho)>0.608$.
In comparison, it has been shown that $\rho\otimes\rho$ is $\B\to\A\C$ bipartite steerable whenever $F_2^+(\rho)>\sqrt{77/192}\approx 0.633$.
Hence, we see that the fully entangled fraction criterion derived here for $\B\to\A:\C$ network steerability is strictly stronger than the previously known criterion for $\B\to\A\C$ bipartite steerability.
\vspace{-2mm}
\section*{Acknowledgments}
\vspace{-3mm}
We thank Yujie Zhang, Jef Pauwels, and Nicolas Brunner for helpful discussion during the course of this work.
This work was supported by NSF grant No. 119348 and DOE InterQnet.

\section{Supplemental Material}

\subsection{Calculation of $g$}

In this section, we provide a calculation of $g=\int\d\hat{r}\d\hat{s}\max_b\hat{r}^{\mathtt{T}}\Lambda_b\hat{s}$.
Writing $\hat{r}^{\mathrm{T}}\Lambda_{b}\hat{s}=\sum_{k}(\Lambda_{b})_{kk}h_{k}$ and $h_{k}\coloneqq \hat{r}_{k}\hat{s}_{k}$, we see that $\hat{r}^{\mathrm{T}}\Lambda_{b}\hat{s}$ will be maximized by choosing the $\Lambda_b$ that applies $\pm 1$ factors to the elements $h_k$ in an optimal way.
If $h_{1}h_{2}h_{3}<0$, we can choose some $\Lambda_{b}$ such that $\hat{r}^{\mathrm{T}}\Lambda_{b}\hat{s}=\sum_k|h_k|$.
When $h_{1}h_{2}h_{3}>0$, the optimal choice is the $\Lambda_b$ that matches the signs of $h_k$ for all components except the one with smallest magnitude.
Taken together, we may write
\begin{equation}\label{eq:max-score}
\max_{b}\hat{r}^{\mathrm{T}}\Lambda_{b}\hat{s}=\sum_{k}|h_{k}|-2\Theta(h_{1}h_{2}h_{3})\min_{k}|h_{k}|.
\end{equation}
Notice that region for which $h_1h_2h_3\geq 0$ covers half the sphere and that we move in/out of that region under the map $\hat{r}\mapsto -\hat{r}$, which leaves every $|h_{k}|$ unchanged.
Hence, we can calculate $g$ as
\begin{align}
    g&=\int\d\hat{r}\d\hat{s}\sum_{k}|r_ks_k|-\int\d\hat{r}\d\hat{s}\min_k|r_k s_k|\notag\\
    &=\frac{3}{4}-I_{\min}\approx 0.685,
\end{align}
where $I_{\min}=\int\d\hat{r}\d\hat{s}\min_k|r_k s_k|$.
This yields a threshold value of $g/3\approx 0.228$.

\subsection{An NLHS model for the RBSM assemblage}
\label{sec:NLHS-for-RSBM}

\begin{figure}[t]
\includegraphics[width=0.35\textwidth]{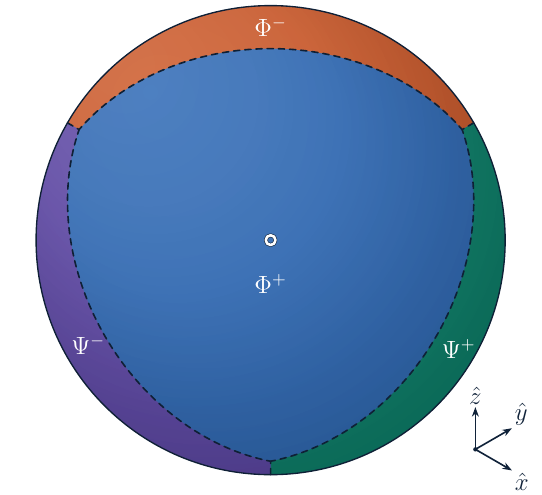}
\caption{Bob's response function in the best-guess NLHS model
for the setting $R=S=\mathbb{I}$. Fixing Charlie's hidden
vector $\hat{s}=(1,1,1)^{\mathrm{T}}/\sqrt{3}$, the four
directions $\Lambda_b\hat{s}$ form the vertices of a regular tetrahedron. For each $\hat{r}$, Bob announces the outcome $b$ associated with the highest score. If Alice's hidden vector $\hat{r}$ lies within the blue region, then $b=\Phi^{+}$ achieves the highest score and Bob announces $\Phi^{+}$. Dashed arcs indicate ties, which Bob breaks uniformly at random. For example, he announces $\Phi^{+}$ or $\Phi^{-}$ with equal probability if $\hat{r}$ lies along the dashed line between the orange and blue regions (excluding the endpoints, where the tie is three-way). The white circle marks $\hat{r}=\Lambda_{\Phi^{+}}\hat{s}$, where the highest score for $\Phi^{+}$ is attained and equal to one. For general settings $(R,S)$, the same rule applies with $\hat{r}\mapsto R^{\mathrm{T}}\hat{r}$ and $\hat{s}\mapsto S^{\mathrm{T}}\hat{s}$.}
\label{fig:bob-vector}
\end{figure}

We derive the assemblage generated by the NLHS model introduced in the main text and show that it reproduces $\overline{\tau}$ whenever $v_1v_2\leq g/3$.

Let $\hat{r}$ and $\hat{s}$ be independently and uniformly distributed on the Bloch sphere.
For fixed $\eta_1,\eta_2\in[0,1]$, the two sources distribute $\hat{r}$ and $\hat{s}$ so that Bob receives both vectors; Alice just receives $\hat{r}$ and subsequently prepares state $\alpha_{\hat{r}}(\eta_{1})=\frac{1}{2}(\mathbb{I}+\eta_{1}\hat{r}\cdot\vec{\sigma})$; and Charlie just receives $\hat{s}$ and prepares $\gamma_{\hat{s}}(\eta_{2})=\frac{1}{2}(\mathbb{I}+\eta_{2}\hat{s}\cdot\vec{\sigma})$.
Given measurement settings $R,S$, at the central node Bob computes $\hat{r}^{\mathrm{T}}R\Lambda_{b}S^{\mathrm{T}}\hat{s}$ for each outcome $b\in\{\Phi^{\pm},\Psi^{\pm}\}$ and announces the one with the highest value. 
If there are ties, he selects randomly among the maximizing $b$ with uniform probability.
This is precisely the selection criteria arising in the definition of $g$ in Eq. \eqref{eq:deterministic-model}.
Figure \ref{fig:bob-vector} depicts the response regions for variable $\hat{r}$ when $\hat{s}$ is fixed and the measurement settings are $R=S=\mathbb{I}$.
The full response function can be expressed using the Heavyside step function $\Theta$ as
\begin{multline}
\quad \quad p(b|R,S,\hat{r},\hat{s})\\
=\frac{\prod_{b'\neq b} \Theta(\hat{r}^{\mathrm{T}}R(\Lambda_{b}-\Lambda_{b'})S^{\mathrm{T}}\hat{s})}{\sum_{b''}\prod_{b'\neq b''}\Theta(\hat r^{\mathrm{T}}R(\Lambda_{b''}-\Lambda_{b'})S^{\mathrm{T}}\hat s)},
    \end{multline}
    where $\Theta(x)=1$ for $x\geq 0$ and $\Theta(x)=0$ if $x<0$. 
We note two important properties of this response function:
\begin{subequations}
    \begin{align}
        p(b|R,S,\hat{r},\hat{s})&=p(b|R,S,-\hat{r},-\hat{s})\label{Eq:response-property-1}\\        p(b|R,S,\hat{r},\hat{s})&=p(b|\mathbb{I},\mathbb{I},R^{\mathtt{T}}\hat{r}, S^{\mathtt{T}}\hat{s}),\label{Eq:response-property-2}
    \end{align}
\end{subequations}
which hold for any choice of $R,S,\hat{r},\hat{s}$.

The assemblage generated using this model then has the form
    \begin{align} \tau_{b|R,S}^{\text{NLHS}}&=\int\mathrm{d}\hat{r}\mathrm{d}\hat{s}\;p(b|R,S,\hat{r},\hat{s})\alpha_{\hat{r}}(\eta_{1})\otimes \gamma_{\hat{s}}(\eta_{2})\notag
\end{align}
Up to an overall factor, each product state $\alpha_{\hat{r}}(\eta_{1})\otimes \gamma_{\hat{s}}(\eta_{2})$ in the integral has a constant term $\mathbb{I}\otimes\mathbb{I}$, two linear terms $\eta_1\hat{r}\cdot\vec{\sigma}\otimes\mathbb{I}$ and $\eta_2\mathbb{I}\otimes\hat{s}\cdot\vec{\sigma}$, and a quadratic term $\eta_1\eta_2\sum_{i,j}(\hat{r}\hat{s}^\mathtt{T})_{ij}\sigma_i\!\otimes\!\sigma_j$.
Since $\mathrm{d}\hat{x}=\mathrm{d}(-\hat{x})$ for any $\hat{x}$, Eq. \eqref{Eq:response-property-1} then implies that the integrals over the linear terms will vanish.
Similarly, since $\mathrm{d}(O\hat{x})=\mathrm{d}\hat{x}$ for any $O\in\mathrm{SO}(3)$, Eq. \eqref{Eq:response-property-2} allows us to replace the quadratic term by 
$\eta_1\eta_2\sum_{i,j}(R\hat{r}\hat{s}^{\mathtt{T}}S^{\mathtt{T}})_{ij}\sigma_i\otimes\sigma_j$.
With $p(b|\hat{r},\hat{s}):=p(b|\mathbb{I},\mathbb{I},\hat{r},\hat{s})$, we can therefore write
  \begin{align} \tau_{b|R,S}^{\text{NLHS}}&=\frac{c_b}{4}\mathbb{I}\otimes\mathbb{I}+\frac{\eta_1\eta_2}{4} \sum_{i,j}(R Q_b S^{\mathtt{T}})_{i,j}\sigma_i\otimes\sigma_j\label{Eq:tau-model}
\end{align}
where
\begin{align}
    c_b&=\int\mathrm{d}\hat{r}\mathrm{d}\hat{s}\;p(b|\hat{r},\hat{s}),& Q_b&=\int\mathrm{d}\hat{r}\mathrm{d}\hat{s}\;p(b|\hat{r},\hat{s})\hat{r}\hat{s}^{\mathtt{T}}.\label{Eq:Qb-defn}
\end{align}

To evaluate $c_b$ and $Q_b$, recall that the four matrices $-\Lambda_b$ form the group of diagonal sign matrices with determinant $+1$.
Since $\Lambda_{\Psi^-}=-\mathbb{I}$, the transformation $\hat{r}\mapsto-\Lambda_b\hat{r}$ permutes the four scores and maps the score of $b$ to that of $\Psi^-$.
Hence,
\begin{align}
    p(b|\hat{r},\hat{s})
    =p(\Psi^-|-\Lambda_b\hat{r},\hat{s}).
    \label{Eq:p-relations}
\end{align}
By invariance of the surface measure, it follows that
\begin{align}
    c_b=c_{\Psi^-}=\frac14,\qquad
    Q_b=-\Lambda_b Q_{\Psi^-},
\end{align}
where we have used $\sum_b c_b=1$.

Furthermore, simultaneous signed permutations of $\hat{r}$ and $\hat{s}$ leave the score of $\Psi^-$ unchanged and permute the remaining three scores.
Thus, for every signed permutation matrix $P$,
\begin{align}
    p(\Psi^-|\hat{r},\hat{s})
    &=p(\Psi^-|P\hat{r},P\hat{s}),\\
    Q_{\Psi^-}&=PQ_{\Psi^-}P^{\mathtt{T}}.
\end{align}
Invariance under sign changes forces $Q_{\Psi^-}$ to be diagonal, while invariance under coordinate permutations makes its diagonal entries equal.
Writing $Q_{\Psi^-}=-\gamma\mathbb{I}$, we therefore obtain
\begin{align}
    Q_b=\gamma\Lambda_b
    \quad \forall\,b\in\{\Phi^\pm,\Psi^\pm\}.
\end{align}

Since Bob announces only maximizing outcomes,
\begin{align}
    g
    &=\int\mathrm{d}\hat{r}\mathrm{d}\hat{s}
    \sum_b p(b|\hat{r},\hat{s})
    \hat{r}^{\mathtt{T}}\Lambda_b\hat{s}\notag\\
    &=\sum_b\tr[Q_b\Lambda_b]
    =12\gamma.
\end{align}
Combining all our findings, we therefore have \begin{align}
    \tau_{b|R,S}^{\text{NLHS}}&=\frac{1}{16}\mathbb{I}\otimes\mathbb{I}+\frac{\eta_1\eta_2}{4}\gamma\sum_{i,j}(R\Lambda_b S^{\mathtt{T}})_{i,j}\sigma_i\otimes\sigma_j\notag\\
    &=\overline{\tau}_{b|R,S}+(\frac{\eta_1\eta_2 g}{48}-\frac{v_1v_2}{16})\sum_{i,j}(R\Lambda_b S^{\mathtt{T}})_{i,j}\sigma_i\otimes\sigma_j.\notag
\end{align}
Thus, for any $v_1v_2\leq g/3$, choosing $\eta_1,\eta_2\in[0,1]$ such that
\begin{align}
    \eta_1\eta_2=\frac{3v_1v_2}{g}
\end{align}
yields $\tau_{b|R,S}^{\text{NLHS}}=\overline{\tau}_{b|R,S}$
for every outcome $b$ and every pair of settings $R,S$.

\subsection{Activation with RBSMs from the Tetrahedral Group}

The bilocal assemblage game $\mathfrak{G}_H$ introduced in Eq. \eqref{eq:deterministic-model} involves an infinite set of measurement settings, $\mc{Y}=\mathrm{SO}(3)\times\mathrm{SO}{(3)}$.
In this section, we consider games with finite measurement settings that are still capable of demonstrating network steering using states $w(v_1)\otimes w(v_2)$.
Notice that in computing the NLHS threshold $\mathsf{NLHS}(\mf{G}_H)$, we only used the fact that $\mc{Y}=\mathrm{SO}(3)\times\mathrm{SO}(3)$ in the last step of the deterministic-response argument\ifdefined\FinitePreview\else, Eq.~\eqref{eq:deterministic-model}\fi.
However, if we let $G\times G$ be any finite subgroup of $\mathrm{SO}(3)\times\mathrm{SO}(3)$ with elements $(R_i,S_j)$ chosen uniformly, then the corresponding bilocal assemblage game $\mathfrak{G}_{G}$ satisfies
\begin{align}\label{eq:finite-game-NLHS}
    \mathsf{NLHS}(\mf{G}_{G})&=\frac{1}{12|G|^2}\max_{\hat{r},\hat{s}}\!\sum_{i,j=1}^{|G|}\max_b\left[\hat{r}^{\mathtt{T}}R_i\Lambda_{b}S_j^{\mathtt{T}}\hat{s}\right].
\end{align}
Since the quantum score is $v_1v_2/4$, a violation for some $v_1=v_2<1/2$
requires $\mathsf{NLHS}(\mathfrak G_G)<1/16$.

Let $C$ cycle $(x,y,z)$ to $(z,x,y)$ and let
$D_{uv}=\mathrm{diag}(u,v,uv)$ for $u,v=\pm1$. The twelve rotations $C^mD_{uv}$, $m=0,1,2$, form the
tetrahedral group $\mathcal T$, a rotational $2$-design.
Take $R_i=C^mD_{uv}$ and $S_j=C^nD_{u'v'}$.
Since $\{\Lambda_b\}_b=\{-D_{uv}\}_{u,v}$, Bob can choose
$\Lambda_b=-D_{uv}D_{u'v'}$, giving
\begin{equation}
 R_i\Lambda_b S_j^{\mathrm T}=-C^mD_{uv}^2D_{u'v'}^2C^{-n}=-C^{m-n}.
\end{equation}
Taking $\hat r=-\hat s=(1,1,1)^{\mathrm T}/\sqrt3$ gives
$-C^{m-n}\hat s=\hat r$ for all $m,n$. Thus Bob attains the largest possible score at every setting and
$\mathsf{NLHS}(\mathfrak G_{\mathcal T})=1/12$.

To lower this pair's score even after Bob optimizes again, take
$O=R_z(\theta)\in\mathrm{SO}(3)$ and $R_i,S_j\in G_\theta=O^{\mathrm T}\mathcal T O$.
Then
\begin{equation}\label{eq:rotated-sore}
 OR_i\Lambda_b S_j^{\mathrm T}O^{\mathrm T}
 =C^m(D_{uv}O\Lambda_bO^{\mathrm T}D_{u'v'})C^{-n}.
\end{equation}
Let $\chi=uvu'v'$. For $O\hat r=-O\hat s=(1,1,1)^{\mathrm T}/\sqrt3$, the cycle fixes these vectors. For $\chi=1$ one of $\Psi^{\pm}$ scores one. Now for $\chi=-1$, $uu'=-vv'$ and $uv'=-vu'$, yielding a score of $-1/3$ for $\Psi^{\pm}$ and $\Phi^{\pm}$ scores $(1\mp 2uu'\cos(2\theta))/3$. Averaging both maxima gives $(2+|\cos(2\theta)|)/3$, with minimal attained at $\theta=\pi/4$.

Thus at fixed $m,n,\chi$ the
eight choices only relabel the outcomes.
Take $u=\chi$ and $v=u'=v'=1$. The matrices in parentheses for $\Phi^\pm$
and $\Psi^\pm$ are, respectively,
\begin{equation}\label{eq:finite-four}
 \begin{pmatrix}0&\pm\chi&0\\ \pm1&0&0\\0&0&\chi\end{pmatrix},
 \qquad
 \begin{pmatrix}\pm\chi&0&0\\0&\pm1&0\\0&0&-\chi\end{pmatrix}.
\end{equation}
Only the $(3,3)$ entry is nonzero for every $b$. Its row and column after
cycling determine $m,n$. Undoing the cycles gives $\chi$ in that entry of
either nondiagonal matrix. Thus $y=(m,n,\chi)$ labels $18$ equiprobable settings.

By fixing $\hat{r}$ and $\hat{s}$, Bob can maximize each term independently. Therefore we replace the $18$ separate maximizations with a single maximization over deterministic responses $\mathbf{b}=(b_{y})_{y}$. Define
\begin{equation}
 K_{\mathbf b}=\sum_{y=(m,n,\chi)}
 C^m D_{\chi 1}O\Lambda_{b_y}O^{\mathrm T} C^{-n}.
\end{equation}
Relabeling $O\hat r,O\hat s$ as $\hat r,\hat s$ in Eq.~\eqref{eq:finite-game-NLHS} and using the variational characterization of the largest singular value gives
\begin{align}
 216\,\mathsf{NLHS}(\mathfrak G_{G_{\pi/4}})
 &=\max_{\mathbf b}\max_{\hat r,\hat s}
 \hat r^{\mathrm T}K_{\mathbf b}\hat s \notag\\
 &{}=\max_{\mathbf b}\max_{\hat s}\|K_{\mathbf b}\hat s\| \notag\\
 &=\max_{\mathbf b}\sigma_{\max}(K_{\mathbf b}),
 \label{eq:finite-op}
\end{align}
where in the second we use Cauchy-Schwarz for saturation, which is attained by choosing $\hat{r}$ in the same direction as $K_{\mathbf{b}}\hat{s}$ whenever this is vector is nonzero. In the last line we use the fact that the operator norm is the largest singular value.

We evaluate Eq. \eqref{eq:finite-op} numerically and obtain
\begin{equation}
     \max_{\mathbf b}\sigma_{\max}(K_{\mathbf b})=\sqrt{168}\simeq12.96148140.
\end{equation}
One maximizing response $\mathbf{b_*}$ yields
\begin{equation}
 K_{\mathbf b_*}=\begin{pmatrix}6&6&6\\4&4&4\\2&2&2\end{pmatrix}.
\end{equation}
Indeed, this matrix is obtained by choosing $\Phi^+$ for $\chi=1$ and, for $\chi=-1$, choosing $\Psi^-$ when $m=0,1$ and $\Psi^+$ when $m=2$, independently of $n$.
Since the three columns are identical, the only nonzero singular value is
\begin{equation}
\sigma_{\max}(K_{\mathbf b_*})
 =\sqrt{3(6^2+4^2+2^2)}=\sqrt{168}.   
\end{equation}
We thus certify network steering whenever
\begin{equation}\label{eq:finite-value}
 v_1v_2>4\,\mathsf{NLHS}(\mathfrak G_{G_{\pi/4}})
 =\frac{\sqrt{42}}{27}\simeq0.24002743.
\end{equation}
For $v_1=v_2=v$, the cutoff is $v\simeq0.489926$. At $v=0.49$ each link still admits an LHS model for all POVMs\ifdefined\FinitePreview\space by the results of Zhang and Chitambar and of Renner\else~\cite{ZhangChitambar2024,Renner2024}\fi.%

\bibliographystyle{unsrt}
\bibliography{quantum_network_steering_references}

\end{document}